\documentclass[letterpaper, 10 pt, conference]{ieeeconf}  

\usepackage[T1]{fontenc}
\usepackage{amsmath,amsfonts}

\usepackage{algorithmic}
\usepackage{algorithm}
\usepackage{array}
\usepackage{textcomp}
\usepackage{stfloats}
\usepackage{url}
\usepackage{verbatim}
\usepackage{graphicx}
\usepackage{textcomp}
\usepackage{mathrsfs} 
\usepackage{graphicx}
\usepackage{textcomp}
\usepackage{MnSymbol}
\usepackage{textcomp}
\usepackage[bbgreekl]{mathbbol}
\usepackage{multirow}
\usepackage{stfloats}
\usepackage{float}   
\usepackage{cuted}    
\usepackage{booktabs}
\usepackage{xcolor}
\graphicspath{{Figures/}}

\usepackage[labelformat=simple,font=footnotesize]{subcaption}

\usepackage[noadjust]{cite}

\DeclareMathOperator{\diag}{diag}
\DeclareMathOperator{\col}{col}

\newtheorem{theorem}{Theorem}%
\newtheorem{lemma}{Lemma}%
\newtheorem{example}{Example}%
\newtheorem{remark}{Remark}%
\newtheorem{assumption}{Assumption}%

\IEEEoverridecommandlockouts                              

\title{\LARGE \bf
Robust MPC Design for Uncertain Systems: A Game Theory Approach$^{*}$
}

\author{Komeil Nosrati$^{1}$, Majid Ghorbani$^{1}$, Juri Belikov$^{2}$, Aleksei Tepljakov$^{1}$, and Eduard Petlenkov$^{1}$
\thanks{$^{*}$This work was supported by the European Union's Horizon Europe research \& innovation programme under the grant agreement No. 101120657, by the Estonian Research Council through the grant PRG1463, by the Estonian Centre of Excellence in Energy Efficiency, ENER (grant TK230) funded by the Estonian Ministry of Education \& Research, and by the European Union and Estonian Research Council via project TEM-TA78.}
\thanks{$^{1}$The authors are with the Department of Computer Systems, Tallinn University of Technology, Estonia (email: {\{komeil.nosrati, majid.ghorbani, aleksei.tepljakov, eduard.petlenkov\}@taltech.ee}).}%
\thanks{$^{2}$The author is with the Department of Software Science,
Tallinn University of Technology, Estonia (email: {juri.belikov@taltech.ee}).}}

\begin{document}


\maketitle

\begin{abstract}
Model predictive control (MPC) excels at handling constraints and achieving high performance, yet struggles to guarantee closed-loop properties under uncertainties. Although various robust MPC (R-MPC) schemes have been developed, they still encounter feasibility challenges in real-time implementation. In this paper, we propose a recursive Riccati equation-based R-MPC approach that employs a game-theoretic framework to handle bounded data uncertainties (BDU) in discrete-time linear systems. First, the original min–max problem is reformulated by stacking the dynamics and uncertainty matrices and combining stage costs over the prediction horizon into a single objective that captures the dynamics of an augmented uncertain system. Then, equality constraints are embedded into the objective via a large penalty parameter, transforming the problem into an unconstrained optimization and, consequently, a two-player game within the BDU framework. To this end, sufficient conditions are derived to guarantee the existence and uniqueness of the solution, enabling tractable computation of the optimal control law via a recursive Riccati equation. Numerical examples demonstrate the superior performance of the proposed R-MPC scheme.
\end{abstract}

\begin{keywords}
Discrete-time, game theory, optimal control, predictive control, robust control, structural uncertainty.
\end{keywords}

\section{Introduction}
Model predictive control (MPC) originated in the late 1960s and early 1970s within the process industries and has since evolved into a powerful and widely adopted control strategy~\cite{i1}. It computes the control action at each sampling instant by solving an online optimization problem based on an explicit model of the system~\cite{i2}. One of its main advantages is the ability to systematically handle physical and design constraints within the control formulation~\cite{i3}, which has led to successful industrial applications, ranging from robotics to electrical power systems and autonomous vehicles~\cite{i4}. Nevertheless, MPC is not always preferred in real-life applications, as it lacks a systematic framework to account for model mismatch, structured feedback uncertainties, and external disturbances~\cite{i5}. While the receding-horizon implementation of MPC provides inherent robustness to small deviations~\cite{i6}, standard MPC schemes generally assume nominal models and do not explicitly account for larger uncertainties~\cite{i7}. Consequently, critical closed-loop properties, including stability, performance, and constraint satisfaction, cannot be assured without explicitly incorporating these uncertainties into the controller design~\cite{i8}.

To address these limitations, robust model predictive control (R-MPC) strategies that handle additive disturbances have been widely investigated~\cite{i9}. Among these, tube-based approaches ensure robustness by constraining system trajectories within a bounded region around a nominal path~\cite{i10}; however, excessively large tubes can restrict the nominal trajectory~\cite{i11}, leading to conservative and suboptimal performance~\cite{i12}. An alternative is to incorporate linear matrix inequalities (LMIs) into the predictive control formulation~\cite{i5}, which reduces conservatism by embedding uncertainties within the optimization problem~\cite{i13}. Nevertheless, LMI-based methods may suffer from infeasibility under large uncertainty sets or stringent constraints, limiting their practical reliability~\cite{i14}. While they ensure rigorous constraint handling and stability~\cite{i15}, the need to solve a convex optimization problem at each sampling instant results in computational burden, making them less suitable for high-dimensional or fast systems~\cite{i16}. In such cases, recursive solution strategies offer a practical alternative by reducing online computation while ensuring solution existence and enabling efficient real-time implementation~\cite{i17}.

Motivated by these limitations and the advantages of recursive solution strategies, this paper proposes a Riccati-based robust MPC that reduces online computational effort while maintaining robustness, with state and input constraints handled via a quadratic programming (QP) problem when needed, making it suitable for real-time implementation. The approach recasts the min–max control problem under bounded data uncertainty (BDU) for discrete-time linear systems as a two-player game, incorporating equality constraints via a penalty term and deriving the optimal control law through a recursive Riccati equation. The main contributions are summarized as follows:
\begin{itemize}
    \item A BDU-based formulation is developed to ensure robustness against structured system uncertainties.
    \item Equality constraints are embedded into the objective using an auxiliary penalty term, transforming the original constrained min–max problem into an unconstrained two-player game-type problem. 
    \item A Riccati-based R-MPC framework is introduced that reduces online computation through an explicit unconstrained control law and a constrained QP with a precomputed Hessian.
    \item The well-posedness of the solution is established, which guarantees existence and uniqueness, forming the theoretical foundation for reliable real-time implementation.
\end{itemize}
This game-theory-based strategy, combined with the penalty formulation, yields superior robustness, as validated by simulations. The penalty term enforces the equality constraints, and the solution is obtained through analytical expressions for the optimal feedback gain and a Riccati recursion. Unlike tube-based MPC, which relies on offline invariant-set computations, and LMI-based MPC, which solves a semidefinite program at each step, the proposed method requires only linear algebra and a scalar search. Despite requiring manual tuning of the penalty weight, the approach remains robust; its automatic selection or replacement with an exact reformulation is left for future work.

\textit{Notations}: $\mathbb{N}$ denotes the natural numbers, and $\mathbb{R}^{n \times m}$ and $\mathbb{R}^n$ denote the spaces of real $n \times m$ matrices and $n$-vectors. For a matrix $A$, $A^\mathsf{T}$ denotes its transpose, $A \succ 0$ ($A \succeq 0$) indicates that $A$ is positive (semi-)definite, and $\|x\|_A^2 = x^\mathsf{T} A x$ is the weighted norm. $I_n$ is the $n$-dimensional identity matrix, and $\mathbf{1}_n$ is the $n$-vector of ones. $S_n$ denotes the lower shift matrix defined by $s_{ij} = \delta_{i,j+1}$, where $\delta_{ij}$ denotes the Kronecker delta. The time and prediction horizons are denoted by $t_f\in \mathbb{N}$ and $l \in \mathbb{N}$, respectively, with $0 \le l \le t_f$. $\dagger$ is the Moore-Penrose pseudoinverse, and $\oplus$ and $\otimes$ are the direct sum and Kronecker product, respectively.

\section{Problem Statement}
Consider a class of linear discrete-time systems with parametric uncertainties over a finite horizon $t_f$, given by
\begin{equation}\label{eq1}
x_{k+1} = A_{\delta} x_k + B_{\delta} u_k, \quad 0 \leq k \leq t_f+l-1,
\end{equation}
where $x \in \mathbb{R}^n$ and $u \in \mathbb{R}^m$ denote the state and control input vectors, respectively, and $l$ is the prediction horizon. The uncertain system matrices are defined as $A_{\delta} = A + \delta A$ and $B_{\delta} = B + \delta B$, with $A \in \mathbb{R}^{n \times n}$ and $B \in \mathbb{R}^{n \times m}$ denoting their nominal values, and $\delta A \in \mathbb{R}^{n \times n}$ and $\delta B \in \mathbb{R}^{n \times m}$ representing parametric perturbations, modeled as
\begin{equation}\label{eq2}
\begin{bmatrix}\delta A & \delta B\end{bmatrix}
= M \Delta
\begin{bmatrix}E_{A} & E_{B}\end{bmatrix},
\end{equation}
where $M \in \mathbb{R}^{n \times 1} \neq 0$, $E_A \in \mathbb{R}^{1 \times n}$, and $E_B \in \mathbb{R}^{1 \times m}$ are known matrices, and $\Delta \in \mathbb{R}$ is an unknown scalar uncertainty satisfying $|\Delta| \le 1$ (see Assumption~\ref{ass2}). The objective is to design a control input $u_k$ using the proposed R-MPC scheme such that the state $x_k$ is driven to the origin, under a set of assumptions on the dynamics of the system and the terminal ingredients that support the proposed formulation.

\begin{assumption}\label{ass1}
The control input and state are subject to linear inequality constraints of the form
\begin{equation}\label{eq3}
\mathbb{U}=\{u \in \mathbb{R}^m \mid F_u u \le g_u\}, \quad \mathbb{X}=\{x \in \mathbb{R}^n \mid F_x x \le g_x\},
\end{equation}
where the matrices $F_u \in \mathbb{R}^{2m \times m}$ and $F_x \in \mathbb{R}^{2n \times n}$, together with the vectors $g_u \in \mathbb{R}^{2m}$ and $g_x \in \mathbb{R}^{2n}$, encapsulate symmetric bounds on each input and state component, respectively.
\end{assumption}

\begin{assumption}\label{ass2}
The scalar uncertainty $\Delta \in \mathbb{R}$ in~\eqref{eq2} is unknown but bounded, i.e., $|\Delta| \le 1$.
\end{assumption}

In the context of MPC, also known as receding horizon control, with prediction horizon $l$, the cost function is
\begin{equation}\label{eq4}
\begin{aligned}
J_k = \|x_{k+l|k}\|_{P_{k+l}}^2+ \sum_{i=k}^{k+l-1} \|x_{i|k}\|_{Q}^2+\|u_{i|k}\|_{R}^2,
\end{aligned}
\end{equation}
where $P_{k+l}$, $Q$, and $R$ are weighting matrices. To ensure a well-posed problem, we impose the following assumption:
\begin{assumption}\label{ass3}
The weights are chosen such that $P_{k+l} \succ 0$, $Q \succ 0$, and $R \succ 0$, ensuring~\eqref{eq4} is convex and further admits a unique optimal solution under appropriate conditions.
\end{assumption}

We define the control input and predicted state sequences over the horizon $l$ as
\begin{equation}\label{eq5}
\begin{aligned}
U_{k}=\col\left\{u_{k+j|k}\right\}_{j=0}^{l-1}, \quad X_{k}=\col\left\{x_{k+j|k}\right\}_{j=1}^l,
\end{aligned}
\end{equation}
where $x_{k|k}$ denotes the current state at the beginning of the $k^{\text{th}}$ horizon. Based on this setup, our goals are as follows:

\begin{enumerate}
    \item For the uncertain system~\eqref{eq1} with $x_{k|k}=x_k$, we aim to compute the optimal state and control input sequences $U_{k}^{*}$ and $X_{k}^{*}$ via the following min-max problem:
    \begin{equation}\label{eq6}
    \begin{aligned}
    \min_{U_{k},X_{k}} \, &\max_{\delta A, \delta B}J_k,\\
    & \text{s.t.} \quad x_{i+1|k}= A_{\delta}x_{i|k}+B_{\delta}u_{i|k}, \,\, \, x_{i|k} \in \mathbb{X},\\
    &U_{k} \in \mathbb{U}^{l}, \, \, X_{k} \in \mathbb{X}^{l}, \, \, k \le i \le k+l-1,
    \end{aligned}
    \end{equation}
    which forms the basis of the R-MPC algorithm.
    \item Determine the conditions for the existence and uniqueness of the computed sequences $X_{k}^{*}$ and $U_{k}^{*}$.
\end{enumerate}

The problem~\eqref{eq6} can be interpreted as a two-player constrained game: the designer minimizes the cost while uncertainties act adversarially within their bounds. To solve this, we use a bounded-data uncertainty (BDU) framework~\cite{a2}, which extends classical quadratic-cost design to R-MPC.

\section{BDU-based R-MPC Algorithm}
A key feature of the BDU formulation is that geometric insights, such as orthogonality and projections, widely used in classical quadratic-cost designs, can be extended to systems with structured, bounded uncertainties. Here, uncertainties act as bounded adversaries, preserving geometric structure while ensuring robust performance. To formalize this, we define the following constrained two-player game problem:
\begin{equation}\label{eq7}
\min_{\zeta} \, \max_{\delta F, \delta g} \; 
f(\zeta) := \|\zeta\|_{V}^2 + \|(F + \delta F)\zeta - (g + \delta g)\|_{W}^2,
\end{equation}
where $F \in \mathbb{R}^{p \times q}$, $g \in \mathbb{R}^p$, and $\zeta \in \mathbb{R}^q$ are the nominal matrix, measurement vector, and unknown vector, respectively, $V \succ 0$ and $W \succ 0$ are weighting matrices, and the perturbations are
\begin{equation}\label{eq8}
\begin{bmatrix}\delta F & \delta g\end{bmatrix} = H \, \Omega \, \begin{bmatrix} E_F & E_g \end{bmatrix}, 
\quad \|\Omega\| \le 1,
\end{equation}
with known matrices \(H, E_F, E_g\). The following lemma provides a solution to this problem.

\begin{lemma}[\cite{a2}]\label{lem1}
Problem~\eqref{eq7} admits a unique solution $\hat{\zeta}$, which is given by
\begin{equation}\label{eq9}
\hat{\zeta} = (\hat{V} + F^{\mathsf{T}} \hat{W}  F )^{-1} \big(F^{\mathsf{T}} \hat{W} g + \hat{\lambda} E_F^{\mathsf{T}} E_g \big),
\end{equation}
where the adjusted weighting matrices are
\begin{align}
\hat{V} &:= V + \hat{\lambda} E_F^{\mathsf{T}} E_F, \label{eq10} \\
\hat{W} &:= W + W H (\hat{\lambda} I - H^{\mathsf{T}} W H)^{\dagger} H^{\mathsf{T}} W. \label{eq11}
\end{align}
and \(\hat{\lambda} \ge 0\) is obtained by solving
\begin{equation}\label{eq12}
\hat{\lambda} := \arg \min_{\lambda \ge \|H^{\mathsf{T}} W H\| } G_\lambda,
\end{equation}
with $G_\lambda := \|\zeta_\lambda\|_{V_\lambda}^2 + \lambda \|E_F \zeta_\lambda - E_g\|^2 + \|(F \zeta_\lambda - g)\|_{W_{\lambda}}^{2}$, and
\begin{equation*}
\begin{aligned}
\zeta_\lambda &:= \big(V_\lambda +F^{\mathsf{T}} W_\lambda F \big)^{-1} \big(F^{\mathsf{T}} W_\lambda g + \lambda E_F^{\mathsf{T}} E_g \big),\\
V_\lambda  &:= V + \lambda E_F^{\mathsf{T}} E_F, \,\, W_\lambda  := W + W H (\lambda I - H^{\mathsf{T}} W H)^{\dagger} H^{\mathsf{T}} W.
\end{aligned}
\end{equation*}
\end{lemma}

\begin{remark}\label{rem1}
Assuming $\hat{\lambda} > 0$, Lemma~\ref{lem1} shows that $\hat{\zeta}$ equivalently solves the weighted least-squares problem
\begin{equation}\label{eq13}
\hat{\zeta} \in \arg\min_{\zeta} J_\zeta, \quad J_\zeta := (\mathcal{F} \zeta - \mathcal{G})^{\mathsf{T}} \mathcal{V} (\mathcal{F} \zeta - \mathcal{G}),
\end{equation}
where $\mathcal{F} = \mathrm{col}\{I, F, E_F\}$, $\mathcal{G} = \mathrm{col}\{0, g, E_g\}$, and $\mathcal{V} = \mathrm{diag}\{V, \hat{W}, \hat{\lambda} I\}$. Since $\mathcal{V} \succ 0$, $\mathcal{F}$ has full column rank, and $[\mathcal{V} \;\; \mathcal{F}]$ has full row rank, the unique solution $\hat{\zeta}$ can alternatively be given as (see Lemmas 2.1 and 2.2 in~\cite{a7}):
\begin{equation}\label{eq14}
\hat{\zeta} =
\begin{bmatrix} 0 \\ 0 \\ 0 \\ I \end{bmatrix}^{\mathsf{T}}
\begin{bmatrix}
V^{-1} & 0 & 0 & I \\
0 & \hat{W}^{-1} & 0 & F \\
0 & 0 & \hat{\lambda}^{-1} I & E_F \\
I & F^{\mathsf{T}} & E_F^{\mathsf{T}} & 0
\end{bmatrix}^{-1}
\begin{bmatrix}
0 \\ g \\ E_g \\ 0
\end{bmatrix}.
\end{equation}
\end{remark}

To derive the R-MPC, problem~\eqref{eq6} can be reformulated with augmented matrices, combining the horizon-wise stage cost into a single augmented objective function subject to the augmented uncertain system dynamics. The constraints are then incorporated as a penalized term with a large scalar weight $\mu > 0$, yielding an unconstrained optimization formulation analogous to the BDU problem~\eqref{eq7}, enabling direct application of Lemma~\ref{lem1}.

\begin{lemma}\label{lem2}
The Problem~\eqref{eq6} can be approximated, for large $\mu > 0$, in an unconstrained augmented form such as
    \begin{equation}\label{eq15}
    \begin{aligned}
    \min_{X_{k},U_{k}} \, &\max_{\delta \bar{B}_1, \delta \bar{B}_2, \delta \bar{A}} J_{\delta,k}^\mu (X_{k},U_{k},\delta \bar{B}_1, \delta \bar{B}_2, \delta \bar{A}),\\
    & \text{s.t.} \quad \underbrace{\begin{bmatrix} F_{X_k} & 0 \\ 0 & F_{U_k} \end{bmatrix}}_{\bar{F}} \underbrace{\begin{bmatrix} X_{k} \\ U_{k} \end{bmatrix}}_{\bar{U}} \leq \underbrace{\begin{bmatrix} g_{X_k} \\ g_{U_k} \end{bmatrix}}_{\bar{g}},
    \end{aligned}
    \end{equation}  
where $F_{U_k} = (I_l \otimes F_u)$, $g_{U_k} = (\mathbf{1}_l \otimes g_u)$, $F_{X_k} = (I_l \otimes F_x)$, $F_{U_k} = (I_l \otimes F_u)$, and $g_{X_k} = (\mathbf{1}_l \otimes g_x)$. In addition,
    \begin{equation*}
    \begin{aligned}
J_{\delta,k}^\mu & = \begin{bmatrix} X_{k} \\ U_{k} \end{bmatrix}^{\mathsf{T}} \begin{bmatrix} \bar{Q}_{k+l} & 0 \\ 0 &  \bar{R}\end{bmatrix} \begin{bmatrix} X_{k} \\ U_{k} \end{bmatrix}\\
& + \left\{\begin{bmatrix} 0 & 0 \\ \bar{B}_{1,\delta} &  -\bar{B}_{2,\delta}\end{bmatrix}\begin{bmatrix} X_{k} \\ U_{k} \end{bmatrix}- \begin{bmatrix} -I \\ \bar{A}_{\delta} \end{bmatrix}x_{k|k} \right\}^{\mathsf{T}} \begin{bmatrix} Q & 0 \\ 0 &  \mu I\end{bmatrix} \left\{ \bullet\right\},
    \end{aligned}
    \end{equation*}
where $\{\bullet\}$ denotes the same expression as in the preceding term. Moreover,
$\bar{A}_{\delta} = \operatorname{col}\{A_{\delta},0,\ldots,0\} = \bar{A} + \delta \bar{A} \in \mathbb{R}^{\bar{n} \times n}$,
$\bar{B}_{2,\delta} = \operatorname{diag}\{B_{\delta},\ldots,B_{\delta}\} = \bar{B}_2 + \delta \bar{B}_2 \in \mathbb{R}^{\bar{n} \times \bar{m}}$, and
$\bar{B}_{1,\delta} = I - \tilde{A}_{\delta} = \bar{B}_1 + \delta \bar{B}_1\in \mathbb{R}^{\bar{n} \times \bar{n}}$, where
$\tilde{A}_{\delta} = S_{l} \otimes A_{\delta} \in \mathbb{R}^{\bar{n} \times \bar{n}}$ with $\bar{n} = l n$ and $\bar{m} = l m$. Furthermore, $\bar{R} = \operatorname{diag}\{R,\ldots,R\} \in \mathbb{R}^{\bar{m} \times \bar{m}}$ and
$\bar{Q}_{k+l} = \operatorname{diag}\{Q,\ldots,Q,P_{k+l}\} \in \mathbb{R}^{\bar{n} \times \bar{n}}$.
\end{lemma}

\begin{proof}
The proof follows directly by rewriting problem~\eqref{eq6} in augmented form as
\begin{equation}\label{eq16}
\begin{aligned}
\min_{X_{k},U_{k}} \, &\max_{\delta \Bar{B}_1, \delta \Bar{B}_2, \delta \Bar{A}} \,
 X_k^\mathsf{T} \Bar{Q}_{k+l} X_k + U_k^\mathsf{T} \Bar{R} U_k + x_{k|k}^\mathsf{T} Q x_{k|k},\\
&\text{s.t.} \quad 
 \Bar{B}_{1,\delta} X_k = \Bar{A}_{\delta} x_{k|k} + \Bar{B}_{2,\delta} U_k.
\end{aligned}
\end{equation}
Stacking the predictions $x_{k+j+1|k} = A_\delta x_{k+j|k} + B_\delta u_{k+j|k}$, $j = 0,\ldots,l-1$, yields the constraint in~\eqref{eq16}, since the $(j+1)$-th block row of $(S_l \otimes A_\delta) X_k$ equals $A_\delta x_{k+j|k}$ for $j \ge 1$, while the $x_{k|k}$ term is collected in $\bar{A}_\delta x_{k|k}$; similarly, the cost~\eqref{eq4} equals the objective in~\eqref{eq16}. Inspired by classical quadratic-cost formulations and penalty function methods (see, e.g.~\cite{a3,a4,a5,a6}), the equality constraint in~\eqref{eq16} can be incorporated into the objective function via a quadratic penalty. For a sufficiently large $\mu > 0$, the problem can be approximated in an unconstrained min-max form as
\begin{equation}\label{eq17}
\begin{aligned}
\min_{X_{k},U_{k}} \, \max_{\delta \Bar{B}_1, \delta \Bar{B}_2, \delta \Bar{A}} \, &
 X_k^\mathsf{T} \Bar{Q}_{k+l} X_k + U_k^\mathsf{T} \Bar{R} U_k + x_{k|k}^\mathsf{T} Q x_{k|k} \\
& + \mu \left\| \Bar{B}_{1,\delta} X_k - \Bar{A}_{\delta} x_{k|k} - \Bar{B}_{2,\delta} U_k \right\|^2,
\end{aligned}
\end{equation}
whose solution converges to that of~\eqref{eq16} as $\mu \to \infty$~\cite{a3}. Stacking~\eqref{eq17} yields $J^\mu_{\delta,k}$, and adding the inequality constraints of~\eqref{eq6} yields~\eqref{eq15}. This completes the proof.
\end{proof}

Lemma~\ref{lem2} shows that the R-MPC problem can be reformulated as an augmented unconstrained min--max optimization problem, and therefore the optimal augmented state-input sequence can be obtained analytically using Lemma~\ref{lem1} together with a suitable identification of the augmented matrices and weighting terms.

\begin{remark}\label{rem2}
Under inactive inequality constraints, the problem~\eqref{eq15} corresponds to a special case of the game-type problem~\eqref{eq7}, obtained by making the following identifications:
\begin{equation}\label{eq18}
\begin{aligned}
V &  \leftarrow \begin{bmatrix} \bar{Q}_{k+l} & 0 \\ 0 &  \bar{R}\end{bmatrix}, & \zeta & \leftarrow \begin{bmatrix} X_{k} \\ U_{k} \end{bmatrix}, & W & \leftarrow \begin{bmatrix} Q & 0 \\ 0 &  \mu I \end{bmatrix} \\ 
F &  \leftarrow \begin{bmatrix} 0 & 0 \\ \bar{B}_{1} &  -\bar{B}_{2}\end{bmatrix}, & g & \leftarrow \begin{bmatrix} -I \\ \bar{A} \end{bmatrix}x_{k|k}, & \delta F & \leftarrow \begin{bmatrix} 0 & 0 \\ \delta \bar{B}_{1} &  -\delta \bar{B}_{2}\end{bmatrix}\\
\delta g  &  \leftarrow \begin{bmatrix} 0 \\ \delta \bar{A} \end{bmatrix}x_{k|k}, & H &  \leftarrow \begin{bmatrix} 0 \\ \bar{M} \end{bmatrix}, & E_F &  \leftarrow \begin{bmatrix} \bar{E}_{B_1} & -\bar{E}_{B_2} \end{bmatrix}\\
E_g &  \leftarrow \bar{E}_{A}x_{k|k}, & \Omega &  \leftarrow \bar{\Delta},
\end{aligned}
\end{equation}
where $\bar{\Delta}=I_l \otimes \Delta \in \mathbb{R}^{l \times l}$, $\bar{M}=I_{l} \otimes M \in \mathbb{R}^{\bar{n} \times l}$, $\bar{E}_{A}=\col \{E_A,0,\cdots,0\} \in \mathbb{R}^{l \times n}$, $\bar{E}_{B_2} = I_l \otimes E_B \in \mathbb{R}^{l \times \bar{m}}$, and $\bar{E}_{B_1}=-S_l \otimes E_A\in \mathbb{R}^{l \times \bar{n}}$, so that $E_F \in \mathbb{R}^{l \times (\bar{n}+\bar{m})}$. Using the mixed-product property of $\otimes$ and~\eqref{eq2}, one obtains $\delta \bar{B}_1 = -S_l \otimes (M\Delta E_A) = \bar{M}\bar{\Delta}\bar{E}_{B_1}$, $\delta \bar{B}_2 = I_l \otimes (M\Delta E_B) = \bar{M}\bar{\Delta}\bar{E}_{B_2}$, and $\delta \bar{A} = \bar{M}\bar{\Delta}\bar{E}_{A}$, which yields~\eqref{eq8} with $\|\bar{\Delta}\| = |\Delta| \le 1$.
\end{remark}

We now state the main result and derive a recursive robust solution for system regulation, giving the R-MPC algorithm.

\begin{theorem}\label{thm1}
Suppose Assumptions~\ref{ass2} and~\ref{ass3} hold, and $\mu^{-1} I - \hat{\lambda}^{-1} \bar{M} \bar{M}^{\mathsf{T}} \succ 0$. Then, with inactive inequality constraints, for the min–max problem~\eqref{eq15}, which approximates~\eqref{eq6}, the unique optimum is computed recursively via a linear state-feedback law $\Bar{U}_k^\ast = K \, x_{k|k}$, or equivalently as

\begin{equation}\label{eq19}
\begin{bmatrix}
\hat{X}_{k} \\
\hat{U}_k
\end{bmatrix}
=
\begin{bmatrix}
L_X \\
L_U
\end{bmatrix} x_{k|k},
\end{equation}
where $L_X$ and $L_U$ are the gains of the MPC given by
\begin{equation}\label{eq199}
\begin{bmatrix}
L_X \\
L_U
\end{bmatrix}
=
\begin{bmatrix}
0 & 0 \\ 0 & 0  \\ 0 & 0  \\  0 & 0\\  I & 0 \\ 0 & I 
\end{bmatrix}^{\mathsf{T}}
{\underbrace{\begin{bmatrix}
\bar{Q}_{k+l}^{-1} & 0 & 0 & 0 & I & 0 \\
0 & \bar{R}^{-1} & 0 & 0 & 0 & I \\
0 & 0 & Q^{-1} & 0 & 0 & 0  \\
0 & 0 & 0 & \mathcal{C} & \mathcal{B}_1 & \mathcal{B}_2  \\
I & 0 & 0 & \mathcal{B}_1^{\mathsf{T}} & 0 & 0 \\
0 & I & 0 & \mathcal{B}_2 ^{\mathsf{T}} & 0 & 0
\end{bmatrix}}_{T}}^{-1}
\begin{bmatrix}
0 \\
0 \\
-I \\
\mathcal{A} \\
0 \\
0
\end{bmatrix},
\end{equation}
with
\begin{equation*}
\begin{aligned}
\mathcal{B}_1 = \begin{bmatrix} \bar{B}_{1} \\ \bar{E}_{B_1}\end{bmatrix}, \quad  \mathcal{B}_2 = -\begin{bmatrix} \bar{B}_{2} \\ \bar{E}_{B_2}\end{bmatrix}, \quad \mathcal{A} = \begin{bmatrix} \bar{A} \\ \bar{E}_{A}\end{bmatrix},
\end{aligned}
\end{equation*}
and $\mathcal{C} = ((\mu^{-1}I - \hat{\lambda}^{-1}\bar{M}\bar{M}^{\mathsf{T}}) \oplus \hat{\lambda}^{-1} I)$, where $\hat{\lambda}$ is determined by solving the following optimization problem
\begin{equation}\label{eq20}
\hat{\lambda} := \arg \min_{\lambda \ge \|\mu \bar{M}^{\mathsf{T}} \bar{M}\| } G_\lambda,
\end{equation}
and $G_\lambda$ is defined in Lemma~\ref{lem1} after applying the identifications introduced in~\eqref{eq18}. Furthermore, the matrix $P_{k+l}$ can be computed recursively via the Riccati difference equation
\begin{equation}\label{eq21}
\begin{aligned}
P_{k+l-1} &= L_X^{\mathsf{T}} \bar{Q}_{k+l} L_X + L_U^{\mathsf{T}} \bar{R} L_U + Q\\ 
& +(\mathcal{B}_1 L_X + \mathcal{B}_2 L_U - \mathcal{A})^{\mathsf{T}} \mathcal{C}^{-1}(\mathcal{B}_1 L_X + \mathcal{B}_2 L_U - \mathcal{A}).
\end{aligned}
\end{equation}
\end{theorem}

\begin{proof}
According to Remark~\ref{rem2}, problem~\eqref{eq15} reformulates as a two-player game within the BDU framework~\eqref{eq7}. By Lemma~\ref{lem1}, and since $(\bar{Q}_{k+l} \oplus \bar{R}) \succ 0$ and $(Q \oplus \mu I) \succ 0$ by Assumption \ref{ass3}, this problem admits a unique optimum, given by~\eqref{eq9} under the identifications in~\eqref{eq18}. Following Remark~\ref{rem1}, this solution is equivalently obtained by solving the weighted least-squares problem~\eqref{eq13}, where the weighting matrix in~\eqref{eq11} is given, by the matrix inversion lemma, by
\begin{equation}\label{eq22}
\hat{W} = (W^{-1}-\hat{\lambda}^{-1}H H^{\mathsf{T}})^{-1}\\
=\diag\{Q,(\mu^{-1} I -\hat{\lambda}^{-1}\bar{M} \bar{M}^{\mathsf{T}})^{-1}\},
\end{equation}
where $\hat{\lambda}$ is the solution of~\eqref{eq12} satisfying $\hat{\lambda} > \|H^{\mathsf{T}} W H\| = \|\mu \bar{M}^{\mathsf{T}} \bar{M}\|$. The matrices in~\eqref{eq13} are therefore
\begin{equation}\label{eq23}
\begin{aligned}
\mathcal{F} = \begin{bmatrix} I & 0 \\ 0 & I \\ 0 & 0 \\ \mathcal{B}_1 & \mathcal{B}_2\end{bmatrix},
\mathcal{G} = \begin{bmatrix} 0\\ 0 \\-I \\ \mathcal{A} \end{bmatrix} x_{k|k},
\mathcal{V} = \begin{bmatrix} \bar{Q}_{k+l} & 0 & 0 & 0\\ 0 & \bar{R} & 0 & 0\\ 0 & 0 & \hat{W} & 0 \\ 0 & 0 & 0 & \hat{\lambda} I \end{bmatrix}.
\end{aligned}
\end{equation}
Since $\mu^{-1} I - \hat{\lambda}^{-1} \bar{M} \bar{M}^{\mathsf{T}} \succ 0$, it follows that $\hat{W} \succ 0$, and hence $\mathcal{V} \succ 0$ because $\hat{\lambda} > 0$, as guaranteed by $\mu > 0$. Thus, the matrix $\begin{bmatrix} \mathcal{V} & \mathcal{F} \end{bmatrix}$ has full row rank, and since $\mathcal{F}$ has full column rank, the solution to~\eqref{eq15} is unique and can alternatively be expressed as in~\eqref{eq14}. Indeed, with $\nu := \mathcal{V}(\mathcal{G} - \mathcal{F}\zeta)$, the normal equations $\mathcal{F}^{\mathsf{T}}\mathcal{V}(\mathcal{F}\zeta - \mathcal{G}) = 0$ of~\eqref{eq13} are equivalent to $\mathcal{V}^{-1}\nu + \mathcal{F}\zeta = \mathcal{G}$ and $\mathcal{F}^{\mathsf{T}}\nu = 0$, whose coefficient matrix is $T$ in~\eqref{eq199}, which yields~\eqref{eq14} and, under~\eqref{eq18}, the gains~\eqref{eq199}. Defining $\mathcal{C} = ((\mu^{-1}I - \hat{\lambda}^{-1}\bar{M}\bar{M}^{\mathsf{T}}) \oplus \hat{\lambda}^{-1} I)$ completes the first part of the proof. To prove the second part, it suffices to substitute this solution, along with \eqref{eq22}, \eqref{eq23}, and $\mathcal{V}$, rewritten as
\begin{equation}\label{eq24}
\begin{aligned}
\mathcal{V}_{\mathcal{C}} = \diag\{\bar{Q}_{k+l},\bar{R},Q,\mathcal{C}^{-1}\},
\end{aligned}
\end{equation}
into the cost function $J_{\zeta}$ in~\eqref{eq13}, yielding
\begin{equation*}
\begin{aligned}
\hat{J}_{\bar{U}_k} 
&= x_{k|k}^{\mathsf{T}} 
\left\|\begin{bmatrix} I & 0 \\ 0 & I \\ 0 & 0 \\ \mathcal{B}_1 & \mathcal{B}_2\end{bmatrix}\begin{bmatrix}
L_X \\
L_U
\end{bmatrix} -\begin{bmatrix} 0\\ 0 \\-I \\ \mathcal{A} \end{bmatrix}\right\|_{\mathcal{V}_{\mathcal{C}}}^2 x_{k|k}\\
&=x_{k|k}^{\mathsf{T}}(\|L_X\|_{\bar{Q}_{k+l}}^{2} + \|L_U\|_{\bar{R}}^{2}  + (\mathcal{B}_1 L_X + \mathcal{B}_2 L_U - \mathcal{A})^{\mathsf{T}}\mathcal{C}^{-1}\\ 
& \times (\mathcal{B}_1 L_X + \mathcal{B}_2 L_U - \mathcal{A})+ Q)x_{k|k}.
\end{aligned}
\end{equation*}
Writing $\hat{J}_{\bar{U}_k} = x_{k|k}^{\mathsf{T}} P_{k+l-1} x_{k|k}$ completes the proof.
\end{proof}

\begin{remark}\label{rem3}
Problem~\eqref{eq15} admits a unique solution when $\mathcal{F}^{\mathsf{T}} \mathcal{V} \mathcal{F} \succ 0$. This holds if $\mu^{-1} I - \hat{\lambda}^{-1} \bar{M}\bar{M}^{\mathsf{T}}$ is positive definite. Under this condition, the matrix $T$ in~\eqref{eq199} is invertible, and the optimal solution is well-defined and unique.
\end{remark}

Building on Theorem~\ref{thm1}, the proposed R-MPC scheme for the uncertain system~\eqref{eq1} is summarized in Algorithm~\ref{alg1}. The algorithm uses a receding horizon strategy, i.e., $u_k = u_{k|k} = [\bar{U}_k^\ast]_1$ is applied to system~\eqref{eq1} at each time step $k$, where $[\cdot]_1$ denotes the first vector element.

\begin{algorithm}[t]
\caption{R-MPC Algorithm.}\label{alg1}
\small
\begin{algorithmic}[1]
\setlength{\itemsep}{0pt}\setlength{\parskip}{0pt}
\STATE \textbf{Input:} $A$, $B$, $M$, $E_{A,B}$, $l$, $Q$, $R$, $P_{k+l}$, $F_{x,u}$, $g_{x,u}$, $\mu$
\STATE \textbf{Initialization:} $x_{0|0} = x_0$
\STATE Construct $\Bar{A}$, $\Bar{B}_{1}$, $\Bar{B}_{2}$, $\Bar{E}_{A}$, $\Bar{E}_{B_{1}}$, $\Bar{E}_{B_{2}}$, $\Bar{M}$, $\Bar{Q}_{k+l}$, $\Bar{R}$, $\Bar{F}$, $\Bar{g}$.
\STATE Construct $U_k$, $X_k$, and $\Bar{U}_{k} = \col\{X_k, U_k\}$.
\STATE Construct the matrices $\mathcal{F}$, $\mathcal{G}$, and $\mathcal{V}$ as in~\eqref{eq23}.
\FOR{$k=t_f$ to $0$}
    \STATE Obtain $\hat{\lambda}$ from~\eqref{eq20} and compute $\mathcal{C}$.
    \STATE Compute MPC gains $L_X$ and $L_U$ by using~\eqref{eq199}.
    \STATE Compute $P_{k+l-1}$ backward in time using~\eqref{eq21}.
\ENDFOR
\FOR{$k=0$ to $t_f$}
    \STATE Compute $\Bar{U}_k^*$ using\footnotemark~\eqref{eq19}.
    \STATE Apply $u_k = [\hat{U}_k]_1$ to system~\eqref{eq1} and measure $x_{k+1}$.
\ENDFOR
\end{algorithmic}
\end{algorithm}
\footnotetext{As noted in Remark~\ref{rem4}, line 12 may alternatively be implemented by solving a QP obtained from~\eqref{eq13}.}

\begin{remark}\label{rem4}
The optimization problem in~\eqref{eq13} can be expressed as a QP by expanding the cost function:
\begin{equation}
J_\zeta = \zeta^{\mathsf{T}} f_1 \zeta + f_2^{\mathsf{T}} \zeta + \text{const},
\end{equation}
where $f_1 = \mathcal{F}^{\mathsf{T}} \mathcal{V} \mathcal{F}$ defines the Hessian and $f_2 = -2 \mathcal{F}^{\mathsf{T}} \mathcal{V} \mathcal{G}$. This formulation is directly compatible with standard numerical solvers such as \texttt{fmincon}, and allows the inclusion of inequality constraints $\Bar{F} \zeta \le \Bar{g}$ when needed. Consequently, in Algorithm~\ref{alg1}, rather than computing $\Bar{U}_k^*$ using~\eqref{eq19}, one may alternatively compute it by minimizing the same quadratic cost $J_\zeta$ for each $k$, and optionally incorporating $\Bar{F} \Bar{U}_k \le \Bar{g}$. Note that~\eqref{eq19} satisfies these constraints only when they are inactive; otherwise, the QP enforces them on the predicted trajectory, with the Hessian $f_1$ computed offline via~\eqref{eq21}.
\end{remark}

\begin{remark}\label{rem5}
The BDU game robustifies the prediction against all admissible uncertainties $|\Delta| \le 1$, while the penalty term enforces the prediction model~\eqref{eq16} approximately, with exactness recovered as $\mu \to \infty$~\cite{a3}. Closed-loop stability and recursive feasibility, which in R-MPC typically require suitable terminal ingredients~\cite{i2,i9}, are not addressed here and are left for future work.
\end{remark}

\section{Simulation Study}
\begin{example}\label{ex1}
Consider the system~\eqref{eq1} with the parameters
\begin{equation}
A = 
\begin{bmatrix}
1.91 & 0.75 & 0.52\\
0 & 1.20 & -0.25\\
0 & 0 & 1.40
\end{bmatrix}, \quad
B = \begin{bmatrix}
1 & 0 & 0\\
0 & 1 & 0\\
0 & 0 & 1
\end{bmatrix},
\end{equation}
and initial condition $x_0 = [-0.2, 0.3, 0.4]^{\mathsf{T}}$. The cost matrices are chosen as $Q = \diag\{1,1,1\}$, $R = \diag\{1,1,1\}$, and terminal cost $P_{k+l} = Q$ with an MPC horizon $l=5$. In addition, the uncertainties $A_{\delta}$ and $B_{\delta}$, which enter as additive perturbations and are defined in~\eqref{eq2}, are assumed to be formed for $|\Delta| \le 1$ and based on the following parameters:
\begin{equation}
M = 
\begin{bmatrix} 
0.90 \\ 
0.25 \\ 
1.00 
\end{bmatrix}, \quad
E_A = 
\begin{bmatrix} 
1.20 \\ 3.00 \\ -1.68 
\end{bmatrix}^{\mathsf{T}}, \quad
E_B = 
\begin{bmatrix} 
0.84 \\ 1.40 \\ -2.16 
\end{bmatrix}^{\mathsf{T}}.
\end{equation}
Simulations follow Algorithm~\ref{alg1} with $\mu = 10^3$ and $\Delta = 0.75$. The value of $\mu$ balances performance, which is insensitive to $\mu$ for $\mu \ge 10^2$, and numerical conditioning, which deteriorates for $\mu > 10^4$. Three control scenarios are considered:
\begin{enumerate}
    \item Standard MPC (S-MPC) on the uncertain system. 
    \item R-MPC on the uncertain system.
    \item S-MPC on the nominal system. 
\end{enumerate}
The designed R-MPC effectively regulates the states $x_1$, $x_2$, $x_3$, as shown in Fig.~\ref{fig1}. As expected, S-MPC performs well on the nominal system, but R-MPC significantly outperforms it under uncertainty while maintaining comparable performance on the nominal system, as supported by the norm and cost analysis. Fig.~\ref{fig:mse cost} further shows that R-MPC quickly drives state norms to zero, whereas S-MPC on the perturbed system exhibits initial deviations. The total cost of R-MPC is lower than that of S-MPC under uncertainty, and its performance closely matches S-MPC on the nominal system. Table~\ref{tab1} reports the MSE and total cost, highlighting the robustness of the proposed approach.
\begin{figure}[!t]
\centering
\begin{subfigure}[b]{0.98\columnwidth}
\includegraphics[width=\textwidth]{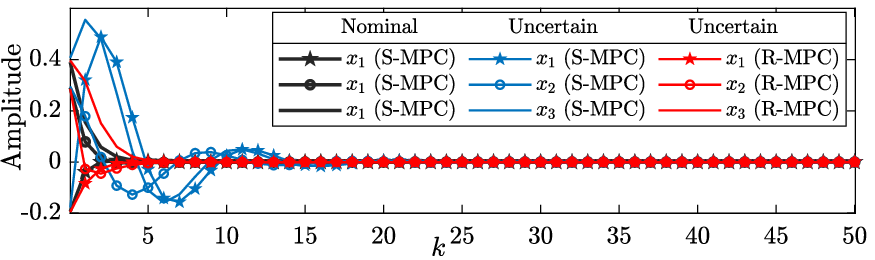}
\caption{State trajectories}
\label{fig1a}
\end{subfigure}\\
\begin{subfigure}[b]{0.98\columnwidth}
\includegraphics[width=\textwidth]{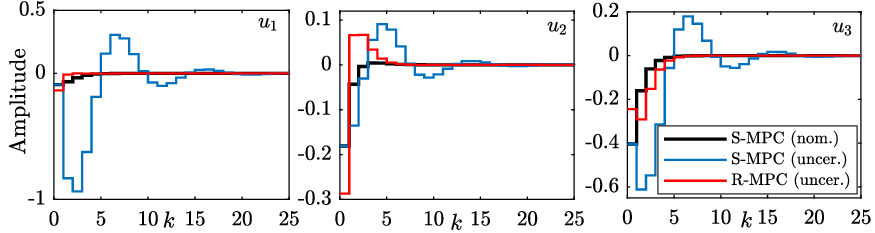}
\caption{Control actions}
\label{fig1b}
\end{subfigure}
\caption{Stabilized states and control inputs for S- and R-MPC.}
\label{fig1}
\end{figure}

\begin{table}[htbp]
\centering
\caption{MSE and Total Cost.}
\label{tab1}
\begin{tabular}{>{\centering\arraybackslash}p{2.5cm} c c c >{\centering\arraybackslash}p{1.5cm}}
\toprule
\multirow{2}{*}{\textbf{Control (system)}} & \multicolumn{3}{c}{\textbf{MSE}} & \multirow{2}{*}{\textbf{Total cost}} \\
\cmidrule{2-4}
 & \textbf{$x_1$} & \textbf{$x_2$} & \textbf{$x_3$} &  \\ 
\midrule
S-MPC (nominal) & $0.0008$ & $0.0019$ & $0.0037$ & $0.5679$ \\
S-MPC  & $0.0123$ & $0.0032$ & $0.0164$ & $4.9638$ \\
R-MPC & $0.0009$ & $0.0018$ & $0.0056$ & $0.7110$ \\
\bottomrule
\end{tabular}
\end{table}

\begin{figure}[!t]
\begin{subfigure}[b]{0.5\columnwidth}
\includegraphics[width=\textwidth]{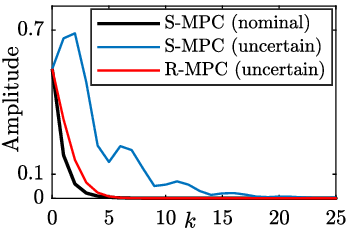}
\caption{Evolution of state norms ($\|x_k\|_2$)}
\label{fig:mse cost1}
\end{subfigure}~
\begin{subfigure}[b]{0.5\columnwidth}
\includegraphics[width=\textwidth]{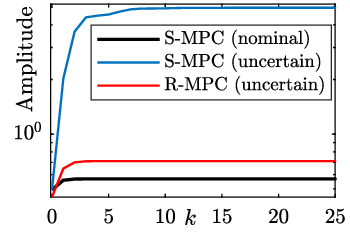}
\caption{Calculated costs}
\label{fig:mse cost2}
\end{subfigure}
\caption{S- and R-MPC comparison: norms and costs.}
\label{fig:mse cost}
\end{figure}

\end{example}

\begin{example}\label{ex2}
This example repeats Example~\ref{ex1} with input and state constraints on the R-MPC controller. The control limits are set to $-0.2 \le u \le 0.05$ and $x_2 \ge -0.03$, with all other parameters unchanged. The constrained R-MPC is implemented using \texttt{fmincon}, following Algorithm~\ref{alg1} and Remark~\ref{rem4} to enforce these limits. Fig.~\ref{fig:constraint} compares state trajectories and control actions of the unconstrained and constrained R-MPC. As expected, regulation is slightly slower under the input constraints, yet all states still converge near zero within the limits. For comparison, Table~\ref{tab_lmi} and Fig.~\ref{fig_lmi} compare the proposed R-MPC with the LMI-based MPC~\cite{i15} under symmetric input constraints $|u_i| \le \bar{u}$. The proposed R-MPC achieves a 13--30\% lower total cost and a 23--38\% lower MSE (summed over the states) with faster convergence, and remains feasible down to $\bar{u} = 0.18$, whereas the LMI-based MPC becomes infeasible for $\bar{u} \le 0.2$.

\begin{figure}[!t]
\begin{subfigure}[b]{0.5\columnwidth}
\includegraphics[width=\textwidth]{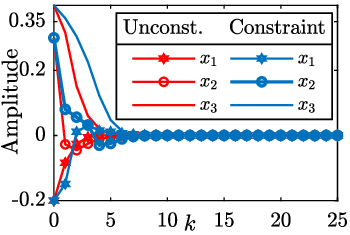}
\caption{State trajectories}
\label{fig:constraint1}
\end{subfigure}~
\begin{subfigure}[b]{0.5\columnwidth}
\includegraphics[width=\textwidth]{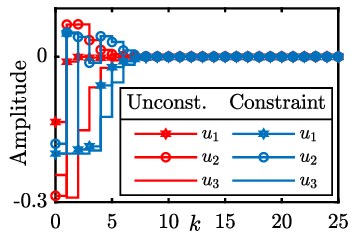}
\caption{Control actions}
\label{fig:constraint2}
\end{subfigure}
\caption{R-MPC: Unconstrained vs. input- \& state-constrained.}
\label{fig:constraint}
\end{figure}
\end{example}

\begin{table}[t]
\centering
\caption{Total cost and MSE of R- \& LMI-MPC ($|u_i| \le \bar{u}$).}
\label{tab_lmi}
\setlength{\tabcolsep}{3.5pt}
\begin{tabular}{clccccc}
\toprule
\textbf{Control} & & $\bar{u}=0.30$ & $0.25$ & $0.22$ & $0.20$ & $0.18$ \\
\midrule
LMI-MPC & Cost & $0.8211$ & $0.9513$ & $1.1495$ & \multirow{2}{*}{infeasible} & \multirow{2}{*}{infeasible} \\
 \cite{i15} & MSE & $0.0109$ & $0.0133$ & $0.0164$ &  &  \\
\midrule
\multirow{2}{*}{R-MPC} & Cost & $0.7110$ & $0.7361$ & $0.7997$ & $0.9142$ & $1.2346$ \\
 & MSE & $0.0084$ & $0.0091$ & $0.0102$ & $0.0122$ & $0.0166$ \\
\bottomrule
\end{tabular}
\end{table}

\begin{figure}[t]
\centering
\begin{subfigure}[b]{0.5\columnwidth}
\includegraphics[width=\textwidth]{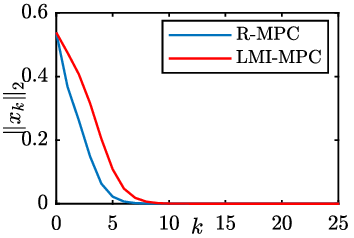}
\caption{State norms}
\label{fig_lmi_a}
\end{subfigure}\hfill
\begin{subfigure}[b]{0.5\columnwidth}
\includegraphics[width=\textwidth]{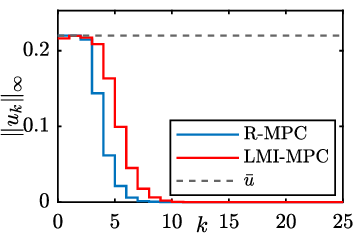}
\caption{Control effort}
\label{fig_lmi_b}
\end{subfigure}
\caption{LMI-based MPC vs. R-MPC: state and control norms.}
\label{fig_lmi}
\end{figure}

\begin{example}\label{ex3}
We repeat Example~\ref{ex1} for 100 experiments, each with a random perturbation $\Delta \in [-1,1]$ applied to the system and input matrices. The objective is to evaluate the sensitivity and robustness of the proposed controller compared to S-MPC under uncertainty. Table~\ref{tab:rmse} summarizes the RMSE for each state across all experiments, reporting both the mean and standard deviation. As shown, S-MPC exhibits substantial variability under perturbations, whereas R-MPC maintains consistently low RMSE values with a standard deviation below $10^{-5}$, demonstrating its robustness. For reference, S-MPC on the nominal system shows no variability (first row). Fig.~\ref{fig:rmse_boxplot} illustrates the RMSE distribution with boxplots\footnote{As the nominal MPC on the unperturbed system shows no variability, it is therefore not reflected in the figure.}:
\begin{itemize}
\item The S-MPC exhibits a wide spread under perturbed conditions, indicating sensitivity to uncertainty.
\item The R-MPC maintains a narrow RMSE band, demonstrating consistent performance across all experiments.
\end{itemize}
These results confirm that the proposed R-MPC reduces sensitivity to perturbations while maintaining low error.

\begin{table}[ht]
\centering
\caption{Robust performance under 100 experiments.}
\label{tab:rmse}
\setlength{\tabcolsep}{5pt}
\begin{tabular}{cccc}
\toprule
\multirow{2}{*}{\textbf{Control (system)}} & \multicolumn{3}{c}{\textbf{Mean $\pm$ Standard Deviation}} \\
\cmidrule{2-4}
 & $x_1$ & $x_2$ & $x_3$ \\
\midrule
S-MPC (nominal) & $0.028 \pm 0.000$ & $0.043 \pm 0.000$ & $0.061 \pm 0.000$ \\
S-MPC & $0.057 \pm 0.033$ & $0.047 \pm 0.006$ & $0.077 \pm 0.029$ \\
R-MPC & $0.031 \pm 0.000$ & $0.043 \pm 0.000$ & $0.075 \pm 0.000$ \\
\bottomrule
\end{tabular}
\end{table}

\begin{figure}[t]
\centering
\begin{subfigure}[b]{0.23\textwidth}
\includegraphics[width=\textwidth]{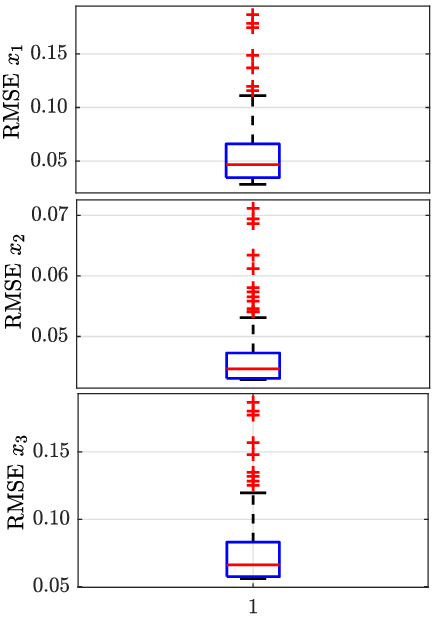}
\caption{S-MPC}
\label{fig4a}
\end{subfigure}
\begin{subfigure}[b]{0.23\textwidth}
\includegraphics[width=\textwidth]{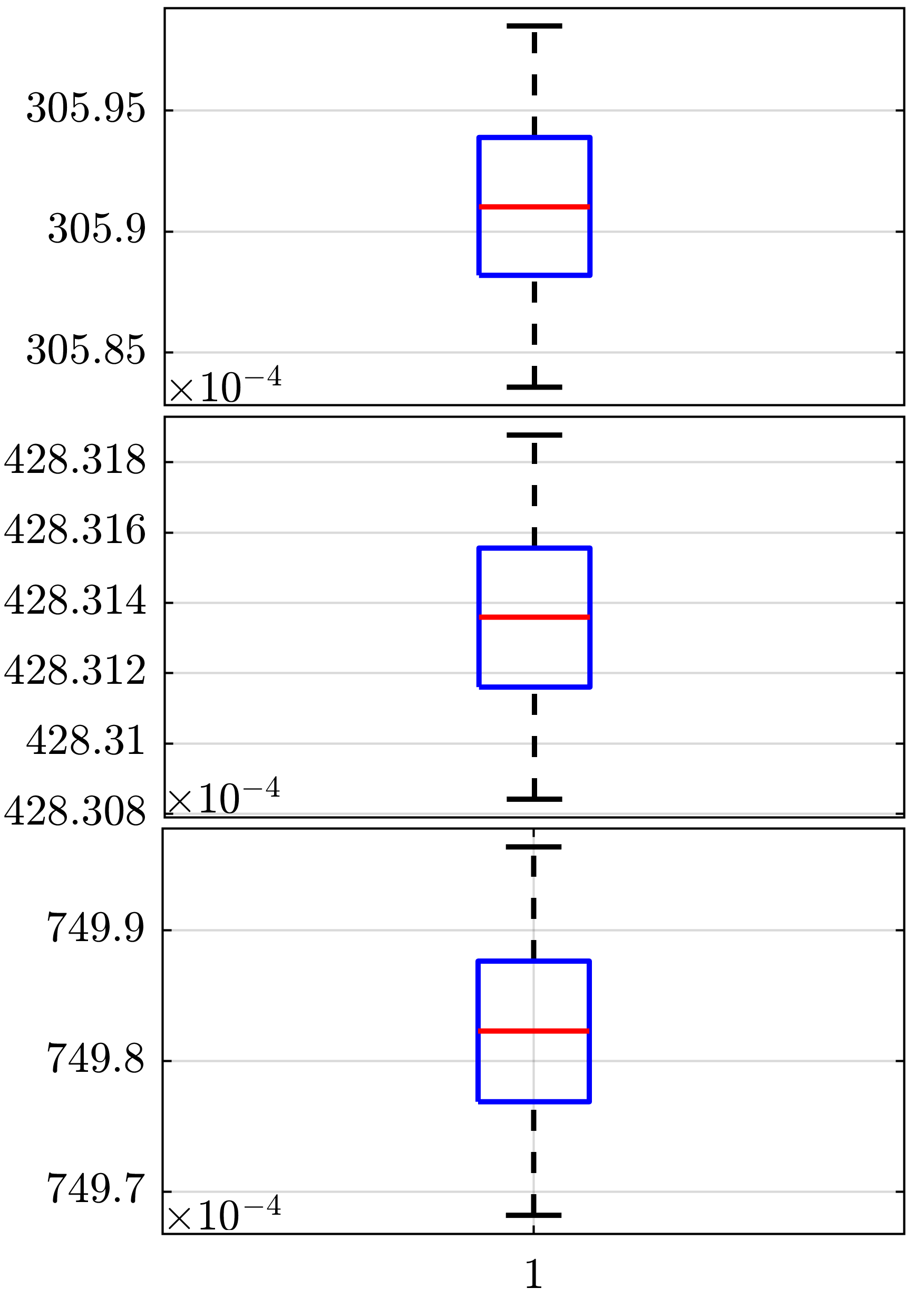}
\caption{R-MPC}
\label{fig4b}
\end{subfigure}
\caption{Box plot of RMSE data under 100 experiments.}
\label{fig:rmse_boxplot}
\end{figure}

\end{example}

\section{Conclusions}
This paper presented a novel Riccati-based R-MPC for discrete-time linear systems with BDU. By reformulating the min–max problem via a game-theoretic approach and embedding equality constraints through a penalty term, the method provides a well-posed solution via a recursive Riccati equation, offering a computationally efficient framework. Its performance was evaluated against S- and LMI-based MPC via one illustrative experiment and 100 randomized trials, demonstrating superior robustness and reduced sensitivity to uncertainties. Although effective, manual penalty tuning may hinder the algorithm’s applicability. Future work will address convergence, closed-loop stability, and recursive feasibility.

\end{document}